\documentclass[letterpaper,twocolumn,10pt]{article}
\usepackage{usenix2019_v3}

\usepackage{graphicx}
\usepackage{booktabs}
\usepackage{amsmath}
\usepackage{tabularx}
\usepackage{comment}
\usepackage{xurl}
\usepackage{enumitem}

\newcommand{\system}{Lodger}
\newcommand{\sw}{\mbox{Lodger-SW}}
\newcommand{\hw}{\mbox{Lodger-HW}}

\providecommand{\step}[1]{\textcircled{\scriptsize #1}}

\begin{document}

\date{}
\title{\Large \bf Lodger: Cutting the Memory Management Overhead of Shared Virtual Addressing}

\author{
{\rm Peizhe Liu}\\
The University of Texas at Austin
\and
{\rm Jovan Stojkovic}\\
The University of Texas at Austin
}

\maketitle

\begin{abstract}
With Shared Virtual Addressing (SVA), which is becoming the standard for accelerators and GPUs,
a process binds its address space to a device, and the device then uses the process's page table.
However, we observe that SVA imposes large memory-management overheads with a single root cause:
the host cannot see which pages a device uses.
Thus, (i) every mapping change waits for a device invalidation, even for pages that the device never used, and
(ii) page aging can swap out pages that the device is using. 
We present \emph{\system{}}, a memory-management design for SVA, which gives the host a record of the pages
that the device uses,
so that only these pages incur invalidations, and page aging counts them as used.
The IOMMU keeps the record as a bit for each page-table entry that it walks for the device.
The challenge is that this bit must be set only for device translations, and cleared once
the device holds no translation via the entry.
\sw{} reuses the extended-accessed bit of Intel IOMMUs in software,
and clears it on aging and along existing invalidations.
\hw{} adds a hardware presence bit that any IOMMU sets when it hands out a translation,
and clears once the translation is invalidated.
On average, \sw{} outperforms Linux by 14.5\% on an Intel server, and \hw{} outperforms Linux by 13.4\% in emulation on an NVIDIA GH200.
\end{abstract}

\vspace{-2mm}
\section{Introduction}
\label{sec:intro}
\vspace{-1mm}

Shared Virtual Addressing (SVA) is becoming the standard way for devices to access memory.
With SVA, a process \emph{binds} its address space to a device, and the device then accesses memory through the process's page table, without pinned buffers or a separate I/O page table~\cite{linux-sva-doc}.
The I/O memory management units (IOMMUs) of Intel~\cite{intel-vtd-spec}, AMD~\cite{amd-iommu-spec}, Arm~\cite{arm-smmuv3-spec}, and RISC-V~\cite{riscv-iommu-spec} all support SVA, and devices such as Intel's Data Streaming Accelerator (DSA)~\cite{intel-dsa-spec} and the GPU of the NVIDIA GH200~\cite{nvidia-grace-hopper} use it.

Unfortunately, sharing the page table with a device has a cost.
The IOMMU walks the page table for the device, and the device caches each translation in its own TLB.
When the host changes the mapping of a page, it must send the device an \emph{invalidation} to drop the old translation, and wait for its acknowledgment.
Moreover, before the host reclaims memory, \emph{page aging} must identify the cold pages~\cite{linux-mglru-doc}, and it must account for the pages that the device uses.
We call these two tasks \emph{device maintenance}.

Our analysis shows that the overheads of device maintenance stem from a single problem: the host cannot see which pages the device uses.
The host can neither read the device TLB nor learn its contents from the IOMMU.
Linux knows only whether a process is bound, so it treats \emph{binding as use}, i.e., it assumes that the device may use any page of a bound process.
This problem manifests in two ways.

First, pages that the device has never used incur invalidations.
For example, Redis servers that load Intel's DSA Transparent Offload (DTO) library~\cite{intel-dto} are bound to DSA, so every copy-on-write and \texttt{madvise} waits for DSA to acknowledge an invalidation.
As a result, on 32 cores, Redis runs at 67.9\% of its unbound throughput during snapshots.
Even with the device idle, binding slows page operations to as little as 18.0\% of their unbound performance on an Intel server (\texttt{mprotect}) and 13.6\% on an NVIDIA GH200 (\texttt{mremap}).
Moreover, this cost grows with the number of bound processes, because they share the invalidation queues of the IOMMU.
As Figure~\ref{fig:mot-scale} shows, the machine frees memory no faster beyond 8 bound processes, and 32 bound processes on the Intel server free memory at 4.4\% of the unbound rate.

Second, page aging cannot see the device.
A device that hits in its TLB sets no accessed bit, so the pages that it is using appear cold, and Linux swaps them out.
On the Intel server, a device that keeps using 4\,GB of memory under a memory limit faults 4.5K times per second on swapped-out pages.
Further, aging visits every page of a bound process for the IOMMU driver, although the driver keeps no record of device accesses.
One aging pass over 64\,GB takes 0.71\,s instead of 0.37\,s, and still 0.70\,s after the process unbinds, because aging continues these visits until the process exits.

To address this problem, we present \emph{\system{}}, a memory-management design that gives the host a \emph{record} of the pages that the device uses, and makes memory management follow this record.
The host skips the invalidation for any page outside the record, and aging counts the pages in the record as used, without visiting pages for the IOMMU driver.
The IOMMU can keep this record, because it walks the page table for every translation that the device holds, and can set a bit for each entry that it walks.
However, this bit must satisfy two requirements.
It must be \emph{device-only}, i.e., set only by translations for the device, and \emph{clearable}, i.e., possible to clear once the device holds no translation through the entry.

\emph{\sw{}} meets both requirements on existing Intel hardware by modifying only the Linux kernel.
Its record is the extended-accessed (EA) bit, which the Intel IOMMU can set in each entry that it walks for a device, and which the CPU never sets~\cite{intel-vtd-spec}.
The challenge is to make this bit clearable, because the IOMMU never clears it, and each clear by software requires an invalidation.
Hence, \sw{} clears EA bits only during aging and wherever the host already sends an invalidation, such as at fork.

However, only the Intel IOMMU provides the EA bit, and only software can clear it.
\emph{\hw{}} is a hardware extension that removes both limitations.
It adds a \emph{presence bit} for each page-table entry, stored in a \emph{record page} beside page-table pages.
An IOMMU sets the presence bit before it hands out a translation, and clears the bit on its own once an invalidation of the translation completes.
We model-check both designs in TLA+ and find no state in which an IOMMU or a device retains an old translation after a mapping change completes.

We evaluate \sw{} on an Intel Xeon server with DSA and IAA accelerators~\cite{intel-iaa-spec}, and \hw{} by emulation on an NVIDIA GH200.
\system{} is very effective.
On Intel, the geometric mean of 26 page operations rises from 48.9\% of unbound Linux to 98.7\% under \sw{}.
Across nine applications, \sw{} outperforms Linux by 14.5\% on average. 
On the GH200, the same 26 operations rise from 52.2\% of unbound performance under Linux to 94.8\% under \hw{}.
Across eight applications, \hw{} outperforms Linux by 13.4\% on average.

This paper makes the following contributions:
\begin{itemize}[leftmargin=*,topsep=2pt,itemsep=2pt,parsep=0pt,partopsep=0pt]
\item A characterization of the memory-management cost of SVA on Intel and NVIDIA platforms, tracing the cost to a single problem: the host cannot see which pages a device uses.
\item \sw{}, a kernel-only design that uses the EA bit of the Intel IOMMU as a record of device use, with the first page aging designed for SVA.
\item \hw{}, a presence bit that any IOMMU sets and clears on its own, evaluated by emulation on an NVIDIA GH200.
\end{itemize}

\vspace{-2mm}
\section{The Cost of Treating Binding as Use}
\label{sec:motivation}
\vspace{-1mm}

This section describes how SVA shares the page table with a device, and then 
shows that the memory-management overheads of SVA stem from a single problem,
which no IOMMU solves today, and that this problem manifests
across platforms.

\begin{figure}[t]
\centering
\includegraphics[width=\columnwidth]{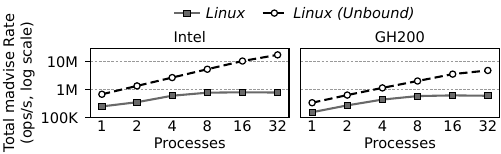}
\vspace{-6mm}
\caption{Total \texttt{madvise} rate of 1 to 32 processes. Beyond 8 bound processes, the machine frees memory no faster.}
\label{fig:mot-scale}
\vspace{-4mm}
\end{figure}

\begin{figure}[h]
\vspace{-2mm}
\centering
\includegraphics[width=\columnwidth]{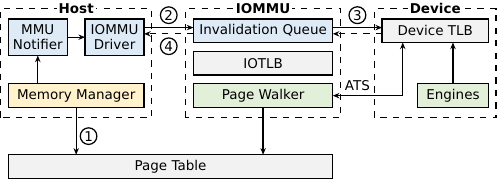}
\vspace{-7mm}
\caption{Structure of Shared Virtual Addressing (SVA).}
\label{fig:bg-sva}
\vspace{-2mm}
\end{figure}

\vspace{1pt}
\noindent \textbf{1. How SVA Shares the Page Table with a Device.}
\label{sec:background}
\label{sec:bg-sva}
\label{sec:bg-inval}
A process \emph{binds} a device when it opens the device or creates a context on it, usually via a vendor library.
The IOMMU driver then assigns the address space of the process a process address space ID (PASID), and passes the root of its page table to the IOMMU,
which from then on translates the requests of the device via this page table~\cite{linux-sva-doc,intel-vtd-spec,amd-iommu-spec,arm-smmuv3-spec,riscv-iommu-spec}.
The process stays \emph{bound} until it unbinds (e.g., by closing the device) or exits.
As Figure~\ref{fig:bg-sva} shows, on a miss in its TLB, the device requests the translation from the IOMMU via Address Translation Services (ATS)~\cite{pcie-base-spec}.
The IOMMU walks the page table, sets the \emph{accessed bit} of the leaf entry, which marks the page as recently used and which the CPU also sets,
caches the translation in its I/O TLB (IOTLB), and returns it to the device.

Because the device caches translations, every mapping change must invalidate them.
The host first clears the page-table entries (\step{1}), and then performs a TLB shootdown~\cite{black-asplos89} and notifies the IOMMU driver.
The driver queues invalidations for the IOTLB and the device TLB at the IOMMU, followed by a wait command (\step{2}).
The device acknowledges each invalidation after it drops the old translation (\step{3}).
An invalidation \emph{completes} when its wait command completes. Only then does the host finish the change (\step{4});
otherwise, the device could write to a freed page.
Invalidations are needed for \texttt{munmap}, \texttt{madvise}, \texttt{mremap}, \texttt{mprotect}, fork, copy-on-write (COW), page migration, and reclaim.
Moreover, freeing a page-table page invalidates the upper-level entry that points to it, and fork invalidates the entire address space.

\vspace{1pt}
\noindent\textbf{2. Root Cause: Binding as Use.}
\label{sec:mot-binding}
When the host changes the mapping of a page, it needs to know whether the device holds a translation for the page.
However, the translation resides in the device TLB, which the host cannot read.
None of the Intel~\cite{intel-vtd-spec}, AMD~\cite{amd-iommu-spec}, Arm~\cite{arm-smmuv3-spec}, and
RISC-V IOMMUs~\cite{riscv-iommu-spec} lets the host query which translations a device holds,
or learn when the device drops one.
The only sign of use that Linux reads from the page table, the accessed bit,
cannot tell the host either, for two reasons.
First, the CPU also sets the bit, so a set bit does not mean that the device used the page.
Second, the IOMMU sets the bit only when it walks the page table, i.e., when the device obtains the translation.
Afterward, the device uses its cached translation without setting the bit, so a clear bit does not mean that the
device stopped using the page.
Hence, Linux knows only whether a process is bound, and treats \emph{binding as use}.
It sends the device an invalidation for every mapping change in a bound process, and during aging,
it visits every page of the process for the IOMMU driver.

\vspace{1pt}
\noindent\emph{Bindings are broad and long-lived, while device use is sparse.}
Applications rarely program a device directly.
Instead, they call vendor libraries, which bind the process when they are loaded or initialized.
For example, Intel's DSA Transparent Offload (DTO) library~\cite{intel-dto} intercepts standard memory functions,
e.g., \texttt{memcpy}, and offloads them to DSA.
DTO binds the process as soon as it is loaded, whether or not the process ever calls \texttt{memcpy},
and binds again in every child that the process forks.
Intel's Query Processing Library (QPL)~\cite{intel-qpl} offloads compression and analytics operations,
such as scans and filters, to IAA.
QPL binds the process when the application initializes its first job, before it submits any work.
Similarly, on the GH200, a process binds the GPU as soon as it creates a
GPU context~\cite{nvidia-open-gpu-kernel-modules}.
Once bound, a process stays bound: no library unbinds while the device is idle,
and the kernel has no mechanism to do so.
Hence, a binding covers the entire address space, from initialization until the process exits.

In contrast, device use is sparse.
A device uses only the buffers that the process passes to it, and libraries often pass even fewer.
For example, DTO offloads only the copies above a size threshold, and leaves smaller copies to the CPU~\cite{intel-dto}.
Thus, by treating binding as use, Linux assumes that the device uses the entire address space for the entire lifetime of the process,
although the device uses only a few buffers at a time.

\vspace{1pt}
\noindent\textbf{3. Invalidations for Pages the Device Never Used.}
\label{sec:mot-untouched}
The first manifestation of binding as use is that every mapping change in a bound process waits for a
device invalidation, even for pages that the device has never used.
To isolate this cost, we run each page operation in two configurations.
In \emph{Linux}, the process binds the device but submits no work to it, so the device holds no
translation for any page of the process.
In \emph{Linux~(Unbound)}, the same process runs without the binding.
Hence, the two configurations differ by the cost of invalidations that the device does not need.
We measure an Intel server with DSA and an NVIDIA GH200 (\S~\ref{sec:sw-micro} and~\ref{sec:hw-micro}).

\vspace{1pt}
\noindent\emph{Every mapping change pays for an invalidation.}
Applications change mappings frequently.
For example, memory allocators return freed memory to the kernel with \texttt{munmap} and \texttt{madvise},
runtimes change page permissions with \texttt{mprotect}, and large buffers grow or move with \texttt{mremap}.
In a bound process, each of these calls ends with an invalidation and a wait for the device's
acknowledgment.
Thus, unmapping a one-page file mapping takes 2.75\,$\mu$s instead of 0.60\,$\mu$s, i.e.,
the unnecessary invalidation takes more than three times as long as the unmap itself.
Across our 24 page operations
with the device idle,
\texttt{mprotect} suffers the most on the Intel server,
dropping to 18.0\% of its performance under \emph{Linux~(Unbound)}, and \texttt{mremap} suffers the most on the
GH200, dropping to 13.6\%.
Applications cannot avoid this cost by making fewer calls, because the kernel also changes
mappings on its own, e.g., for copy-on-write after fork, page migration, and reclaim.
Moreover, the cost increases when the device is busy with other work.
On the Intel server, a \texttt{madvise} that frees anonymous memory reaches 35.4\% of its unbound
performance when the device is idle, and only 25.3\% when the device concurrently works on a
buffer that the \texttt{madvise} does not touch.

\noindent\emph{The cost grows with the number of bound processes.}
Processes that share no memory should scale with the number of cores.
Figure~\ref{fig:mot-scale} tests this: 1 to 32 processes repeatedly free
their own anonymous memory with \texttt{madvise}, and we report the total rate across the machine.
Without the binding, the rate grows 25.98$\times$ from 1 to 32 processes on the Intel server
and 14.41$\times$ on the GH200.
With the binding, the rate stops growing at 8 processes on both platforms,
and at 32 processes reaches only 4.4\% and 12.3\% of the unbound rate, respectively.
The reason is that all bound processes share the invalidation queues of the
IOMMU.
A wait command completes only after every invalidation ahead of it, so each process also waits for the
invalidations of the others.
Hence, a shared hardware queue serializes processes that share no memory and whose pages the device never used,
and adding cores adds no throughput.

\vspace{1pt}
\noindent\emph{Impact on applications.}
We take Redis as an example.
To save a snapshot, Redis forks a child that writes the dataset to disk, while the parent continues to serve reads and writes.
Each write to a page that the parent still shares with the child triggers a copy-on-write, which changes a mapping, and the child calls \texttt{madvise} to free values that it has written.
Redis spends CPU cycles copying large values in memory, and DTO offloads these copies to
DSA without any change to Redis.
However, once Redis loads DTO, it is bound to DSA, so every copy-on-write and \texttt{madvise} waits for DSA to acknowledge an
invalidation, although DSA touches only the buffers of large copies.
As a result, with 32 cores, we measure that Redis runs at 67.9\% of its unbound throughput
during snapshots.

\vspace{1pt}
\noindent\textbf{4. Page Aging is Blind to the Device.}
\label{sec:mot-aging}
\label{sec:bg-aging}
The second manifestation of binding as use is in page aging.
When memory runs short, Linux reclaims pages, and aging decides which ones.
Aging reads and clears the accessed bits of page-table entries in passes, and treats a page whose accessed bit was set since its previous pass as used,
and any other page as cold.
Hence, aging chooses well only if it sees the accesses to each page.

\vspace{1pt}
\noindent\emph{Pages that the device is using appear cold.}
The IOMMU sets the accessed bit only when the device obtains a translation, and the device then
uses its cached translation without re-setting the bit.
Hence, once aging clears the bit, a page that the device keeps using looks cold, and reclaim can swap it out.
The device then faults on these pages,
and each fault stalls the device until the host
brings the page in.
To measure this effect, we run a process with two working sets of 4\,GB each, under a memory limit that
cannot hold both.
The CPU writes the first working set once and never accesses it again, and the device then uses it repeatedly.
Meanwhile, the CPU writes the second working set, which fills memory and forces Linux to reclaim pages.
Thus, only the device keeps the first working set in use, and aging should keep it in memory.
However, the device faults on swapped-out pages 4.5K times per second on the Intel server and 9.9K
times per second on the GH200.

\vspace{1pt}
\noindent\emph{Aging visits every page for the IOMMU driver, even after unbinding.}
For a bound process, aging also performs extra, but unnecessary, work.
KVM maps the memory of a virtual machine via its own page table~\cite{kvm-ols07}, so it subscribes to
the \emph{MMU notifier} of the process~\cite{linux-kvm-mmu-notifier}, i.e., the kernel interface that reports page-table changes.
Aging asks each subscriber, page by page, whether it accessed the page.
The IOMMU driver also subscribes, but only to learn when to send invalidations.
Aging cannot tell the two apart, so it visits every mapped page for the driver,
which keeps no record of device accesses.
Hence, one pass over 64\,GB takes 0.71\,s instead of 0.37\,s on the Intel server,
and 66\,ms instead of 34\,ms on the GH200.
Aging keeps these visits until the process exits,
so after unbinding, a pass still takes 0.70\,s and 67\,ms, respectively.

\vspace{1pt}
\noindent\textbf{5. Summary.}
\label{sec:mot-requirements}
The overheads of SVA share a single root cause: the host cannot see which pages a device uses,
so Linux treats binding as use.
Thus, (i) bound processes pay for invalidations of pages that the device never used,
at a cost that grows with the number of bound processes, and (ii) page aging both swaps out pages that
the device is using and wastes work on every page.
To our knowledge, we are the first to observe these costs, and simple fixes do not remove them.
Unbinding a device when it is idle does not help while it is in use,
the accessed bit cannot distinguish the device from the CPU, and returning to pinned buffers and
separate I/O page tables gives up the benefits of SVA.
Instead, the host must learn which pages the device uses, which is challenging.
Only the IOMMU can record device use, and the record must be
\emph{device-only}, \emph{clearable} although each safe clear requires an invalidation,
and safe to consult concurrently with mapping changes, as a missed entry lets the device write to a freed page.

\vspace{-3mm}
\section{\system{}: Device-Aware Memory Management for SVA}
\label{sec:design}
\vspace{-2mm}

\label{sec:principle}

We use the insights from \S~\ref{sec:motivation} to 
propose \system{}, which gives the host a \emph{record} of the pages that
the device uses, and makes memory management follow this record in both tasks of device maintenance.
When the host changes a mapping, it sends an invalidation only if the record contains the page.
When the host ages pages, it counts a page in the record as used, and does not visit pages for the IOMMU driver.
Hence, a page that the device has never used incurs no device maintenance, like a page of an unbound process.

The record must capture every translation that the device obtains. %
The host cannot read the device TLB or observe the device getting a
translation. The IOMMU walks the page table for every such translation.
Hence, \system{} lets the IOMMU keep the record: as the IOMMU walks the page table for the device,
it sets a bit for each entry that it walks.
If the bit of an entry is clear, the device holds no translation via the entry, and the host can change
the entry without notifying the device.
Building the record on such a bit raises three challenges.

\vspace{1pt} \noindent \emph{C1: The bit must be device-only.}
Only translations for the device may set the bit.
The accessed bit fails this requirement, because the CPU also sets it.

\vspace{1pt} \noindent \emph{C2: The bit must be clearable at low cost.}
Without clearing, pages that the device stopped using would count as used, and incur invalidations, forever.
However, the device does not report when it drops a translation, so the host can clear a bit safely only
together with an invalidation, which is the cost that \system{} aims to remove.

\vspace{1pt} \noindent \emph{C3: Skipping must be safe under concurrency.}
The IOMMU sets bits concurrently with the host.
If the host reads a clear bit for an entry through which the IOMMU is handing out a translation,
it skips a necessary invalidation, and the device can write to a freed page.

\vspace{1pt} \noindent\textbf{Two Variants.}
\system{} needs a device-only bit that the IOMMU sets as it walks the page table.
Whether such a bit exists depends on the IOMMU.
Hence, \system{} comes in two variants.
Both variants keep the same record and follow the same algorithms,
and differ only in which bit forms the record and in who clears that bit.
\underline{First}, existing Intel IOMMUs already provide such a bit, so \system{} can be deployed on them today with
software changes alone.
\emph{\sw{}} is this software-only variant.
It modifies the Linux kernel and meets \emph{C1} with the extended-accessed (EA) bit of the Intel IOMMU,
\emph{C2} by clearing EA bits only where the host already pays for an invalidation or ages a page,
and \emph{C3} with a simple rule for clears in progress. 
\underline{Second}, the IOMMUs of AMD, Arm, and RISC-V provide no such bit.
Hence, we also propose \emph{\hw{}}, a hardware variant for any IOMMU.
It adds a presence bit that the IOMMU both sets and clears,
so that clearing costs the host nothing,
and meets \emph{C3} with an ordering protocol between the host and the IOMMU.

\vspace{-3mm}
\subsection{\sw{}: A Software-Only Variant for Existing Intel IOMMUs}
\label{sec:design-sw}
\vspace{-1mm}

\begin{figure}[t]
\centering
\includegraphics[width=\columnwidth]{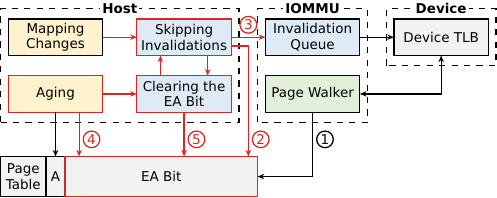}
\vspace{-6mm}
\caption{Structure of \sw{}. 
A is the accessed bit, and red marks what \sw{} adds or changes.}
\label{fig:design-sw}
\vspace{-5mm}
\end{figure}

\sw{} 
improves efficiency 
 on  
existing hardware by changing the OS kernel.
It adds three mechanisms (Figure~\ref{fig:design-sw}):
it skips unnecessary invalidations, makes aging read the EA bit, and clears EA bits
with few extra invalidations.

\vspace{1pt} \noindent\textbf{A Device-Only Bit in Existing Hardware.}
Besides the accessed bit, the Intel IOMMU defines an EA bit in each page-table entry~\cite{intel-vtd-spec}.
Once software enables the EA bit for an address space, the IOMMU sets the EA bit in every entry that it
walks for the device, at every level, before it caches the translation or returns it to the device (\step{1}).
The CPU never sets the EA bit\footnote{On x86, Linux keeps its userfaultfd write-protect flag in bit 10, where the IOMMU sets the EA bit, so \sw{} moves this flag to bit 57.}, so the bit is device-only and meets \emph{C1}.
However, Linux leaves the EA bit disabled for SVA.
\sw{} enables the EA bit when a process binds a device, so that the IOMMU records every later device translation.

\vspace{1pt} \noindent\textbf{Skipping Unnecessary Invalidations.}
The challenge in skipping is timing.
Linux first clears a batch of entries and only then sends one invalidation for the range of the batch,
by which time the old entries, and their EA bits, are gone.
Hence, \sw{} reads the EA bit of each entry at the moment it clears the entry, and notes whether any bit in the
batch is set (\step{2}).
If no bit is set, the device holds no translation for the batch, so \sw{} neither sends an invalidation
nor waits for an acknowledgment.
Otherwise, it sends one invalidation for the range of the batch, as Linux does (\step{3}).
\sw{} always flushes the CPU TLBs as Linux does.

Some invalidations cover more than one leaf entry, e.g., when the host frees a page-table page,
or when fork invalidates the entire address space.
\sw{} need not read every leaf entry in such a range, as the IOMMU sets the EA bit of every upper-level entry before it caches that entry~\cite{intel-vtd-spec}.
Hence, no translation passes through an upper-level entry whose EA bit is clear.
When the host frees a page-table page, \sw{} reads only the EA bit of the entry that points to the page,
sends no invalidation if the bit is clear, and invalidates the entire range that the page maps otherwise.
Likewise, for an invalidation of the entire address space, \sw{} sends nothing if the EA bits of all
top-level entries are clear.

\vspace{1pt} \noindent\textbf{Aging.}
Aging misses the device because the device sets no accessed bit while it hits in its own TLB.
The EA bit resides in the entry that aging already reads.
Hence, \sw{} makes aging read both bits, and count a page as used if either bit is set (\step{4}).
As a result, aging no longer swaps out pages that the device uses only through its TLB, and learns of this use
without querying any component.
\sw{} also removes the wasted visits.
For any subscriber, Linux visits the pages whose accessed bit is clear, while \sw{} visits them only for
subscribers that can report accesses, such as KVM.
Hence, aging no longer visits every page for the IOMMU driver, either while the process is bound or after it unbinds.

\vspace{1pt} \noindent\textbf{Clearing the EA Bit.}
\emph{C2} is the key challenge of \sw{}.
The IOMMU never clears the EA bit, and it does not learn when the device drops a translation.
Hence, the EA bit of a page stays set after the device stops using it, and the page incurs invalidations forever.
The host cannot simply clear the bit.
If the device still held a translation through the entry, it would keep using the page without walking the page
table, the IOMMU would never set the bit again, and the host would later skip a necessary invalidation.
Thus, every clear needs an invalidation, so clearing bits periodically would reintroduce the cost that \sw{} intends to remove.

\sw{} 
clears EA bits where the host already pays for an
invalidation or where it must decide about a page anyway (\step{5}).
First, some operations already rewrite entries and send an invalidation:
fork, an \texttt{mprotect} that reduces permissions, and writeback.
\sw{} clears the EA bits as these operations rewrite the entries, so the clears ride on already sent invalidations.
For example, when Redis forks to save a snapshot, fork clears the EA bits of the parent as it write-protects the
entries, so a later COW in the parent sends no invalidation.

Second, aging always decides for each page.
When the accessed bit of an entry is clear but its EA bit is set, the device may or may not still
use the page.
\sw{} 
keeps the page, clears the EA bit, and sends one invalidation for
each page-table page in which it cleared bits.
If the device still uses the page, its next access makes the IOMMU walk the page table and set the EA bit
again (\step{1}).
Otherwise, the page becomes cold, and later changes to its mapping send no invalidation.
Thus, aging adds at most one invalidation per page-table page in each pass,
and only for pages that the device used.

\sw{} clears the EA bits of upper-level entries in the same two cases.
Fork clears those of the top-level entries.
When aging clears the leaf EA bits in a page-table page, it also clears the EA bit of the entry that
points to the page, and its invalidation covers the entire range of that entry.

\vspace{1pt} \noindent\textbf{Safety.}
Clearing opens a window that \emph{C3} must close.
A clear completes only when its invalidation completes on every IOMMU, and until then, a device can
still hold a translation through an entry whose EA bit is already clear.
Hence, while a process has a clear in progress, \sw{} sends the invalidation for every batch of the process,
as Linux does.
With this rule, \sw{} maintains the invariant that, while a process has no clear in progress,
no IOMMU or device holds a translation through an entry whose EA bit is clear.

\vspace{1pt} \noindent\textbf{Cost.}
\sw{} adds two costs to memory management: the reads of EA bits and the clears of EA bits during aging.
A read is cheap, because the EA bit resides in the entry that the host is already changing or reading.

\vspace{-2mm}
\subsection{\hw{}: A Hardware Variant for Any IOMMU}
\label{sec:design-hw}
\vspace{-1mm}

\sw{} shows that a record of device use removes the overheads of SVA, but the EA bit limits it in two ways.
First, only the Intel IOMMU provides the EA bit, and the IOMMUs of AMD, Arm, and RISC-V set only an accessed bit, which fails \emph{C1}.
Second, the IOMMU never clears the EA bit, so the host must clear it with invalidations, and can do so only at the few points where it already pays for one
or ages a page.

\begin{figure}[t]
\centering
\includegraphics[width=\columnwidth]{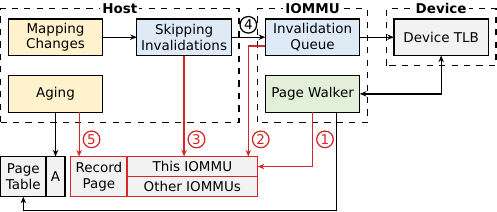}
\vspace{-6mm}
\caption{Structure of \hw{}. Red marks what changes from Figure~\ref{fig:design-sw}.}
\label{fig:design-hw}
\vspace{-6mm}
\end{figure}

\hw{} (Figure~\ref{fig:design-hw}) removes both limitations with a \emph{presence bit} that any IOMMU can maintain.
The insight is that the IOMMU already observes both ends of the life of a translation in the device: it hands out the translation, and it waits for invalidations that end it.
Hence, the IOMMU can set the bit when a translation begins and clear it when the translation ends, without help from the host, devices, or PCIe.

\vspace{1pt} \noindent\textbf{The Presence Bit.}
As the IOMMU walks the page table for a device, it sets the presence bit of each entry before it reads the entry, at every level (\step{1}), and hence before it caches the translation or returns it to the device.
Once every device behind the IOMMU has acknowledged the invalidations that cover the translation, the IOMMU clears the bit (\step{2}).
An upper-level entry may lead to many translations, so only an invalidation of its entire range clears its bit.
If a device drops a translation on its own, the IOMMU does not learn of it, and the bit stays set until the next invalidation that covers the translation.
This choice is conservative: the host may send an unnecessary invalidation, but never skips a necessary one.
If the device uses the page again after its bit is cleared, the IOMMU walks the page table and sets the bit again (\step{1}).
Hence, \hw{} maintains the invariant that, if the presence bit of an entry is clear, neither the IOMMU nor the devices behind it hold a translation through the entry (\S~\ref{sec:correctness}), and the host can change the entry without notifying them.

\vspace{1pt} \noindent\textbf{Record Pages.}
Two constraints determine where the presence bits reside.
First, the host must be able to read a bit after it changes or clears the entry, because Linux sends the invalidation after it clears a batch.
Second, each IOMMU must record its own translations, so that the host can invalidate only at the IOMMUs that need it.
A single bit inside the entry meets neither constraint.
Hence, \hw{} stores the presence bits outside the page table, in \emph{record pages}.
The host pairs each page-table page with a record page and allocates the two together, and both the host and the IOMMU locate the record page from the address of the page-table page.
A record page contains one row of presence bits for each IOMMU, with one bit for each entry of the page-table page, and each IOMMU writes only its own row.
A record page cannot be added to an existing page-table page, and any process can bind a device, so every page-table page of every process has a record page.

\vspace{1pt} \noindent\textbf{Races.}
The IOMMU updates presence bits concurrently with the host.
Two races could make the host skip a necessary invalidation, and invalidations of the entire address space could make clearing expensive.
\hw{} handles all three.

First, the host could read a clear bit while the IOMMU walks the old entry.
To order these accesses, the IOMMU sets the bit before it reads the entry (\step{1}), and the host changes the entry before it reads the rows (\step{3}).
Each side writes its own state before it reads the state of the other side, so if the host does not see the bit, the IOMMU reads the new entry.

Second, an invalidation could clear the bit of a translation that the IOMMU hands out while the invalidation is in flight.
The new translation would then survive with a clear bit.
Hence, if the IOMMU walks an entry while an invalidation that covers the entry is in flight, it marks the entry in its own \emph{in-flight row} of the record page, and does not clear the presence bit of a marked entry when that invalidation completes.
If several such invalidations are in flight together, the IOMMU retains the mark until the last of them completes.

\begin{table*}[t]
\centering
\footnotesize
\caption{Microbenchmarks.}
\label{tab:micro-intel}
\begin{tabularx}{\textwidth}{@{}lX@{}}
\toprule
Microbenchmark & Description \\
\midrule
munmap-1, munmap-10 & LEBench~\cite{lebench-sosp19} maps 1 or 10 pages of a file, accesses them, and unmaps them; reports the time per call. \\
madv-file, madv-anon, madv-shared & \texttt{tlb\_flush1}--\texttt{3} of will-it-scale~\cite{will-it-scale} repeatedly write one page of a private file mapping, anonymous memory, or a shared file mapping, discard the page with \texttt{MADV\_DONTNEED}, and read it back; reports operations per second. \\
madv-free & Our variant of \texttt{tlb\_flush2} discards the anonymous memory with \texttt{MADV\_FREE} instead; reports operations per second. \\
mprotect & libMicro~\cite{libmicro} switches two pages between read-write and no access; reports the time per call. \\
mremap & The kernel selftest \texttt{mremap\_test}~\cite{linux-mremap-test} moves mappings to new addresses; reports the sum of its per-test times. \\
msync & vm-scalability~\cite{vm-scalability} writes a mapped file and synchronizes it back; reports throughput. \\
fork, fork-big, fork-huge & LEBench forks a process with 0, 6,000, or 12,000 additional regions mapped; reports the time per fork. \\
COW & vm-scalability forks, and the child binds the device and writes the anonymous memory inherited from the parent sequentially, which triggers copy-on-write (COW); reports throughput. \\
migrate & The usemem tool of vm-scalability allocates memory, and migratepages~\cite{numactl} moves it back and forth between the two processors; reports pages per second from the kernel's migration counter. \\
KSM-merge, KSM-unmerge & The kernel selftest \texttt{ksm\_tests}~\cite{linux-ksm-tests} merges identical pages with kernel samepage merging (KSM) and unmerges them; reports MB per second. \\
THP-split, THP-collapse & Our microbenchmark changes the protection of one base page in each transparent huge page (THP) of a 1\,GB region to split the huge pages, and collapses a 1\,GB region of base pages into THPs; reports the time per huge page. \\
swap-seq, swap-rand & vm-scalability writes anonymous memory sequentially or randomly under a 16\,GB limit; reports throughput. \\
file-seq, file-rand & vm-scalability reads a mapped file sequentially or randomly under a 16\,GB limit; reports throughput. \\
aging, aging-unbind & The kernel ages 64\,GB of anonymous memory of a bound process (after unbinding, \emph{aging-unbind}); reports time per pass. \\
madv-anon (Busy), COW (Busy) & \emph{madv-anon} and \emph{COW} while the device works on a separate buffer. \\
swap-device & The device repeatedly uses a working set of $W$ bytes that the CPU writes once and never accesses again, while the process writes another $W$ bytes under a memory limit; reports device faults per second on swapped-out pages. \\
\bottomrule
\end{tabularx}
\vspace{-4mm}
\end{table*}

Third, an invalidation of the entire address space, e.g., the one from fork, would require the IOMMU to clear its row in every record page of the process.
Instead, each row carries an \emph{epoch}, and each IOMMU keeps one epoch for each address space.
Epochs reside in memory that the host allocates at binding, so it reads them with ordinary loads.
When an invalidation of the entire address space completes, the IOMMU advances its epoch for the address space, and every row with an older epoch reads as empty.
A row that the IOMMU writes while such invalidations are in flight takes the epoch that follows the last of them, so it does not read as empty afterward.

\vspace{1pt} \noindent\textbf{Using the Presence Bit.}
The host follows the rules of \S~\ref{sec:design-sw} for skipping invalidations and for aging, with three simplifications.
First, because the presence bits survive the change of an entry, the host reads the rows once per batch, just before the invalidation, instead of as it clears each entry (\step{3}).
Second, if a bit is set, the host sends the invalidation only to the IOMMUs whose rows have the bit set (\step{4}).
If no bit is set, the host does not interact with any IOMMU.
Third, the host never clears a bit.
When aging reads an entry whose accessed bit is clear and whose presence bit is set (\step{5}), it keeps the page for another pass and, like \sw{}, sends one invalidation for each page-table page in which it finds such entries.
The IOMMU clears the bits when the invalidation completes, as it does for the invalidations of fork, \texttt{mprotect}, and writeback.
Hence, \hw{} needs no rule for clears in progress.

\vspace{1pt} \noindent\textbf{Cost.}
On the host, \hw{} adds two costs: the record pages, which every process incurs, and the reads of rows.
On the IOMMU, \hw{} sets the presence bit of an entry at most once between two invalidations that cover it, and adds nothing to translations that hit in the IOTLB.

\vspace{-3mm}
\section{Correctness}
\label{sec:correctness}
\vspace{-2mm}

We specify \sw{} and \hw{} in TLA+~\cite{lamport-tla02} and check them with the TLC model checker~\cite{tlc-charme99}.
TLC checks the invariant that each design relies on to skip invalidations (\S~\ref{sec:design-sw} and~\ref{sec:design-hw}).
It also checks that no IOMMU or device retains an old translation once a mapping change completes.
Each specification models two devices behind one or two IOMMUs, an upper-level entry pointing to a page-table page with two leaf entries, and a host that unmaps pages, reduces permissions, ages pages, forks, and frees the page-table page.
TLC explores 675M distinct states for \sw{} (up to three host operations, two IOMMUs), and 614M (up to three operations, one IOMMU) and 60M (up to two operations, two IOMMUs) for \hw{}, and finds no violation.

\begin{table*}[t]
\centering
\footnotesize
\caption{Applications on the Intel server.}
\label{tab:apps-intel}
\begin{tabularx}{\textwidth}{@{}lX@{}}
\toprule
Application & Description \\
\midrule
Apache+PHP~\cite{apache-httpd} & Apache runs PHP~\cite{php} through \texttt{mod\_php}, which requires prefork, and IAA compresses the PHP output; reports requests per second of wrk~\cite{wrk} with 400 connections (90\% fetch 1,000 static pages of 10\,KB and 10\% fetch 200K PHP pages cached in APCu~\cite{apcu}). \\
nginx+PHP-FPM~\cite{nginx,php-fpm} & The workload of \emph{Apache+PHP}, served by nginx and PHP-FPM; reports requests per second. \\
Redis (Snapshot)~\cite{redis} & Writes at full rate and saves a snapshot every minute; reports throughput during snapshots, with 262K values of 4\,KB and 100 connections of memtier~\cite{memtier} per instance. \\
Redis (AOF Rewrite) & Writes at full rate, rewriting the append-only file every minute; reports throughput during rewrites; 8.4M values of 32\,B per instance. \\
Redis (Full Sync) & All replicas restart and their primaries run full syncs under the writes of \emph{Redis (Snapshot)}; reports throughput during syncs. \\
Valkey~\cite{valkey} & The workload of \emph{Redis (Snapshot)}; reports throughput during snapshots. \\
Memcached~\cite{memcached} & One process with a thread per core serves one write per ten reads from memtier; reports throughput; 262K values of 4\,KB per core. \\
PostgreSQL~\cite{postgresql} & TPC-B-like~\cite{tpc-b} transactions of pgbench~\cite{pgbench} at scale 130 with two connections per core and \texttt{synchronous\_commit} off; reports transactions per second. \\
DuckDB~\cite{duckdb-sigmod19} & The 22 queries of TPC-H~\cite{tpc-h} at scale 100; reports the total time. \\
MonetDB~\cite{monetdb} & The 22 queries of TPC-H at scale 20; reports the total time. \\
DESeq2~\cite{deseq2-gb14} & Differential expression analysis of RNA-seq data with forked parallel workers; reports time of \texttt{DESeq()}; 60K genes, 200 samples. \\
\bottomrule
\end{tabularx}
\vspace{-3mm}
\end{table*}

\begin{figure*}[t]
\centering
\includegraphics[width=\textwidth]{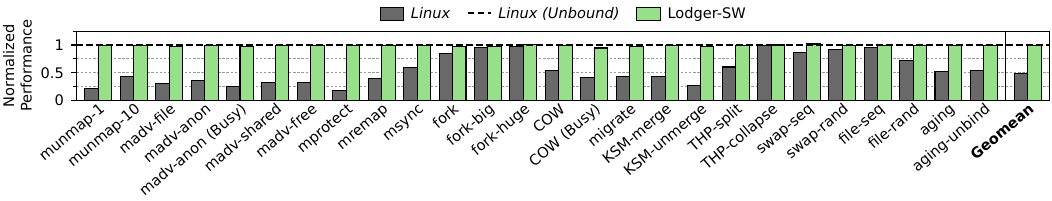}
\vspace{-8mm}
\caption{Performance of the 26 microbenchmarks on the Intel server, normalized to \emph{Linux~(Unbound)}.}
\label{fig:micro-intel}
\vspace{-4mm}
\end{figure*}

\vspace{-3mm}
\section{Evaluation of \sw{}}
\label{sec:sw-eval}
\vspace{-2mm}

\label{sec:sw-method}

\noindent\textbf{Platform.}
We run the experiments on a server with two 32-core Xeon Gold 6548Y+~\cite{intel-xeon-6548y}
processors and 256\,GB of memory.
Each processor has one DSA~\cite{intel-dsa-spec} and one IAA~\cite{intel-iaa-spec},
 both using the Intel IOMMU~\cite{intel-vtd-spec}.
The server runs Ubuntu 22.04 and swaps to zswap~\cite{linux-zswap}.
\sw{} adds 1,404 lines of code to Linux 7.3.5\footnote{We developed \system{} with the assistance of AI coding agents.},
all in memory management except the 11 lines in the Intel IOMMU driver that enable the EA bit.

\noindent\textbf{Configurations.}
Each experiment compares three configurations.
\emph{Linux~(Unbound)} and \emph{Linux} run unmodified Linux, and the process binds the device only in \emph{Linux}.
In \emph{\sw{}}, the same bound process runs on the \sw{} kernel.
To test whether simpler fixes suffice, we also build four alternative approaches on Linux.
\emph{Lazy Unbind} unbinds the device after it has been idle for 1\,s and binds it again on its next use.
\emph{Group Invalidation} lets concurrent invalidations share one wait for completion.
\emph{A-Bit Gate} skips the invalidation for an entry whose accessed bit is clear, as virtual pinning does for I/O page tables~\cite{virtpin-asplos27}, and sends an invalidation when the kernel clears an accessed bit.
\emph{No ATS} disables ATS on the queues of DSA and IAA, so the devices cache no translations.

\noindent\textbf{Microbenchmarks.}
Table~\ref{tab:micro-intel} lists the microbenchmarks.
Unless we vary the number of processes, each microbenchmark runs one instance,
with each of its processes on its own core.
The bound process opens a queue on each of the two DSAs, one per processor, but submits no work.
Thus, except in the \emph{Busy} microbenchmarks and \emph{swap-device}, the
device uses none of the pages of the process, and the measurements capture only the cost that
binding adds to each operation.

\noindent\textbf{Applications.}
Table~\ref{tab:apps-intel} lists applications.
They run unmodified and bind DSA through DTO~\cite{intel-dto},
except \emph{Apache+PHP} and \emph{nginx+PHP-FPM}, which bind IAA through
zlib-accel~\cite{intel-zlib-accel}.
Each application runs on 1 to 32 cores of one processor,
with one hardware thread per core, and its vendor library binds the devices of both processors.
A single-threaded application runs one instance per core.
The load generators run on the other processor.
We disable automatic NUMA balancing.
We run each experiment three times and report the mean.

\noindent\textbf{Memory Pressure.}
We limit the memory of each application at three levels of pressure (low, medium, and high). Across applications, the limits average 80\%, 70\%, and 60\% of their peak footprint without a limit.
These runs use 32 cores.

\vspace{-3mm}
\subsection{Microbenchmarks}
\label{sec:sw-micro}
\vspace{-1mm}

\noindent\textbf{Page Operations.}
Figure~\ref{fig:micro-intel} shows the performance of the 26 microbenchmarks.
Under \emph{Linux}, the binding alone halves
their geometric mean, to 48.9\% of \emph{Linux~(Unbound)}, while \emph{\sw{}} reaches 98.7\%.
Short operations suffer the most, because an invalidation takes 2.2\,$\mu$s regardless of
the number of pages that it covers:
\emph{mprotect} takes 0.49\,$\mu$s under \emph{Linux~(Unbound)}, and falls to 18.0\% under \emph{Linux}.
A busy device acknowledges an invalidation later, so \emph{madv-anon} falls from 35.4\% with
the device idle to 25.3\% with it busy.
Under \emph{Linux}, an aging pass takes 0.71\,s instead of 0.37\,s, and still 0.70\,s
after unbinding (\emph{aging-unbind}).
\emph{\sw{}} sends no invalidation for pages that the device never used,
and visits no pages for the IOMMU driver, so an aging pass takes 0.38\,s in both cases.

\begin{figure*}[t]
\centering
\includegraphics[width=\textwidth]{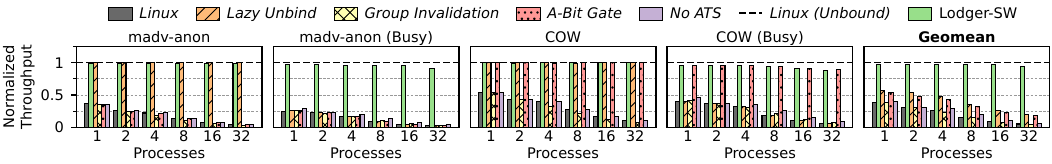}
\vspace{-7mm}
\caption{Throughput of \emph{madv-anon} and \emph{COW} with 1 to 32 bound processes on the Intel server, normalized to \emph{Linux~(Unbound)}.}
\label{fig:scale-intel}
\vspace{-3mm}
\end{figure*}

\noindent\textbf{Scalability.}
Figure~\ref{fig:scale-intel} shows the throughput of \emph{madv-anon} and \emph{COW} with 1 to 32 bound processes.
Under \emph{Linux}, throughput stops growing at 8 processes, because all bound processes wait on the
same invalidation queues. %
With 32 processes and the devices idle, \emph{Linux} reaches only 4.4\% of \emph{Linux~(Unbound)} in
\emph{madv-anon} and 10.3\% in \emph{COW}.
\emph{\sw{}} sends no invalidations, so it remains above 98.7\% of \emph{Linux~(Unbound)} at every process
count with the devices idle, and above 87.3\% with them busy.

\begin{figure}[t]
\centering
\includegraphics[width=\columnwidth]{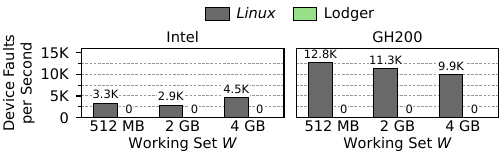}
\vspace{-7mm}
\caption{Faults per second of the device on swapped-out pages in \emph{swap-device} on the Intel server and the GH200.}
\label{fig:p2}
\vspace{-4mm}
\end{figure}

\begin{figure*}[t]
\centering
\includegraphics[width=\textwidth]{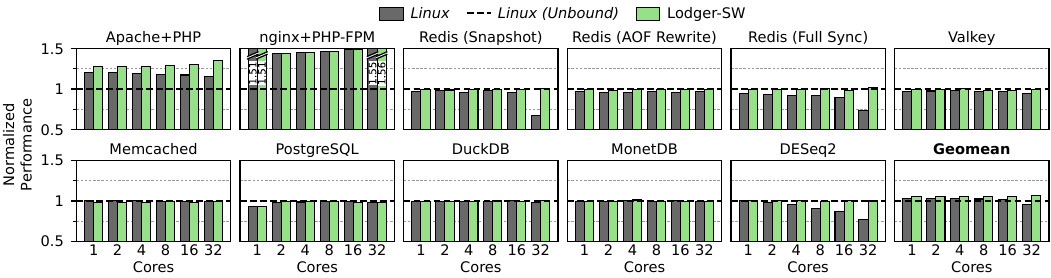}
\vspace{-7mm}
\caption{Performance of applications on 1 to 32 cores on the Intel server, normalized to \emph{Linux~(Unbound)}.}
\label{fig:apps-intel}
\vspace{-5mm}
\end{figure*}

\noindent\textbf{Alternative Approaches.}
Figure~\ref{fig:scale-intel} also shows the four alternative approaches,
none of which matches \emph{\sw{}} in all cases.
\emph{Lazy Unbind} matches \emph{Linux~(Unbound)} while the device is idle,
but \emph{Linux} once it is busy.
\emph{Group Invalidation} shares the waits, and \emph{No ATS} keeps translations out
of the device TLB, but both still send an invalidation for every mapping change.
Hence, with 32 processes, both reach at most
4.4\% of \emph{Linux~(Unbound)} in \emph{madv-anon} and 10.2\% in \emph{COW}.
\emph{A-Bit Gate} helps only for pages that the CPU has not accessed.
It matches \emph{Linux} in \emph{madv-anon}, because the CPU has accessed every
discarded page, and stays within 2.0 percentage points of \emph{\sw{}} in \emph{COW},
because fork creates each entry of the child with its accessed bit clear.

\noindent\textbf{Device Faults.}
Figure~\ref{fig:p2} shows the device faults on swapped-out pages in \emph{swap-device}.
Under \emph{Linux}, aging misses the device, which faults 2.9K to 4.5K times per second.
Under \emph{\sw{}}, aging reads the EA bit and keeps these pages, so the device never faults.

\vspace{-4mm}
\subsection{Applications}
\label{sec:sw-apps}
\vspace{-1mm}

\begin{figure*}[t]
\centering
\includegraphics[width=\textwidth]{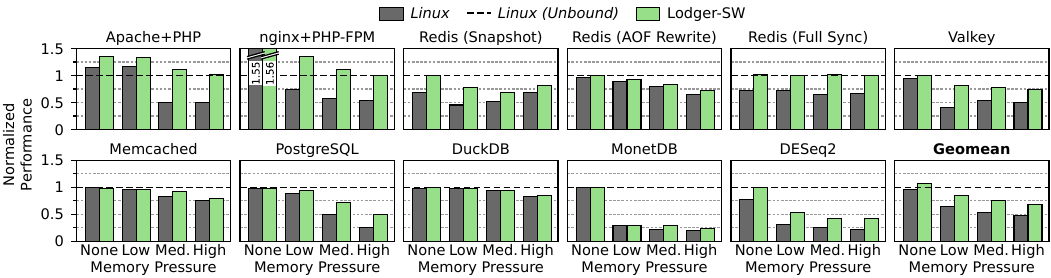}
\vspace{-7mm}
\caption{Performance at three levels of memory pressure on the Intel server, normalized to \emph{Linux~(Unbound)} without a limit.}
\label{fig:mem-intel}
\vspace{-4mm}
\end{figure*}

Figure~\ref{fig:apps-intel} shows the performance of the applications on 1 to 32 cores.
The geometric-mean gain of \emph{\sw{}} over \emph{Linux} grows from 1.5\% on 1 core to 11.7\% on 32 cores,
because an application pays for its binding on every mapping change of its bound processes,
and as the core count grows, more of these processes share the invalidation queues.
The largest speedup is 1.48$\times$, in \emph{Redis (Snapshot)} on 32 cores.
DTO binds both the server and its snapshot child, so under \emph{Linux}, every COW of the
server and every \texttt{madvise} of the child sends an invalidation.
On 32 cores, these invalidations arrive faster than the queues complete them,
while \emph{\sw{}} sends none of them.
In contrast, \emph{nginx+PHP-FPM}, \emph{Memcached}, \emph{PostgreSQL}, \emph{DuckDB}, and \emph{MonetDB}
rarely change their mappings, so \emph{Linux} and \emph{\sw{}} perform the same.
Finally, \emph{Apache+PHP} and \emph{nginx+PHP-FPM} exceed \emph{Linux~(Unbound)} in both bound
configurations, because IAA compresses their PHP output, which \emph{Linux~(Unbound)} compresses on the CPU.

\vspace{-2mm}
\subsection{Memory Pressure}
\label{sec:sw-mem}
\vspace{-1mm}

Figure~\ref{fig:mem-intel} shows the performance of the applications on 32 cores at the three
levels of memory pressure.
\emph{\sw{}} outperforms \emph{Linux} on average by 31.3\%, 41.2\%, and 44.2\% under low, medium, and high pressure,
because Linux sends an invalidation for every page that it reclaims from a bound process.
The largest speedup is 2.17$\times$, in \emph{Apache+PHP} under medium pressure.
Its server processes share the APCu cache, and reclaim unmaps a shared page from every process that maps it.
\emph{nginx+PHP-FPM}, \emph{PostgreSQL}, and \emph{MonetDB} gain significantly only
under pressure, so their gains come from reclaim.
In contrast, \emph{DuckDB} keeps its buffer pool within 80\% of the limit, so reclaim takes almost only
cached file pages that no process maps.
Under high pressure, \emph{\sw{}} reaches at least 95.1\% of \emph{Linux~(Unbound)} under the same limit
for every application.
Overall, across all core counts and limits, \emph{\sw{}} outperforms \emph{Linux} by 14.5\% on average.

\vspace{-2mm}
\subsection{Cost of \sw{}}

\label{sec:sw-overhead}
\sw{} adds two sources of overhead:
the host reads the EA bit of each entry that it changes in a bound process, and aging clears the EA bits of pages that the device used.

\noindent\textbf{EA-Bit Reads.} We run \emph{madv-anon} in a bound process with the device idle, so the host reads the EA bits but sends no invalidation.
The reads add 6\,ns to the 1.5\,$\mu$s of one \emph{madv-anon} operation, i.e., 0.4\%, because the EA bit resides in the entry that the host is already changing.

\noindent\textbf{EA-Bit Clears.} To measure the clears, we time eight consecutive aging passes over 64\,GB of memory that the CPU writes and the device then writes again.
The first pass finds the accessed bits set, so it clears no EA bits.
The second pass finds the accessed bits clear, and clears the EA bits of 16.8M entries with 32,770 invalidations, one per page-table page.
Over the eight passes, aging takes 2.99\,s.
In an unbound process, in which the CPU performs both writes, it takes 2.69\,s. Thus, the clears add 0.30\,s, i.e., 11.1\%.
This cost pays off: for a page that the device no longer uses, the clear lets every later change of its mapping skip the invalidation that slows a one-page \texttt{munmap} to 21.9\% of its performance under \emph{Linux~(Unbound)}.

\vspace{-4mm}
\section{Evaluation of \hw{}}
\label{sec:hw-eval}
\vspace{-1mm}

\begin{table*}[t]
\centering
\footnotesize
\caption{Applications on the GH200.}
\label{tab:apps-gh200}
\begin{tabularx}{\textwidth}{@{}lX@{}}
\toprule
Application & Description \\
\midrule
MuST~\cite{must} & Materials simulation of the CoCrFeMnNi alloy in which SCILIB-Accel~\cite{scilib-accel} offloads the matrix operations to the GPU, with each page of a matrix migrated to HBM3 before its first use on the GPU; reports the time per migrated page. \\
DeepSpeed~\cite{deepspeed-kdd20} & ZeRO-Offload~\cite{zero-offload-atc21} training of Qwen3-14B~\cite{qwen3} that keeps the optimizer state in pageable host memory; reports the CPU time that the GPU driver's migration thread spends per migration batch when training begins. \\
HF Transformers~\cite{transformers-emnlp20} & First generation with Qwen3-14B and a static cache; reports the compilation time that PyTorch~\cite{pytorch2-asplos24} measures. \\
Diffusers~\cite{diffusers} & First image of Stable Diffusion XL~\cite{sdxl-iclr24} after regional compilation; reports the compilation time that PyTorch measures. \\
vLLM~\cite{vllm-sosp23} & Cold start of the vLLM engine with Qwen3-14B and the default configuration; reports the compilation time that vLLM measures. \\
nnU-Net~\cite{nnunet-nm21} & Start of training with the default trainer on the heart dataset of the Medical Segmentation Decathlon~\cite{msd-nc22} at 3D full resolution; reports the compilation time that PyTorch measures. \\
TensorRT-LLM (Prefill)~\cite{tensorrt-llm} & Qwen3-14B requests with long inputs and short outputs under piecewise CUDA graphs~\cite{trtllm-piecewise-cuda-graph}; reports the host time of a prefill step with 8,192 input and 16 output tokens at 32 concurrent requests. \\
TensorRT-LLM (Decode) & Qwen3-14B requests at a concurrency that falls between two batch sizes with captured CUDA graphs; reports the time per output token with 1,024 input and 256 output tokens at 48 concurrent requests. \\
RAPIDS-singlecell~\cite{rapids-singlecell} & Out-of-core processing of 1.3M cells~\cite{tenx-1m-neurons} up to principal component analysis; reports the total time. \\
\bottomrule
\end{tabularx}
\vspace{-4mm}
\end{table*}

\label{sec:hw-method}

\begin{figure*}[t]
\centering
\includegraphics[width=\textwidth]{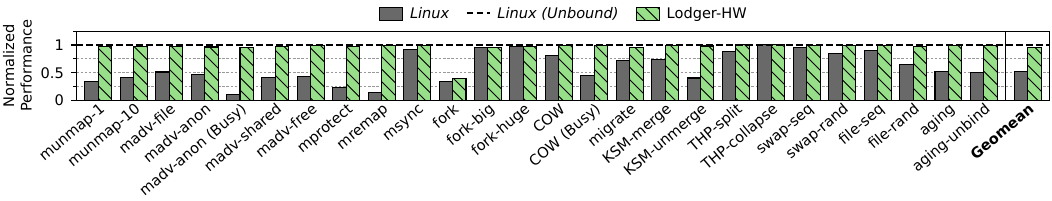}
\vspace{-7mm}
\caption{Performance of the 26 microbenchmarks on the GH200, normalized to \emph{Linux~(Unbound)}.}
\label{fig:micro-gh200}
\end{figure*}

\noindent\textbf{Platform.}
We run the experiments on a GH200~\cite{nvidia-grace-hopper}.
Its Grace CPU has 72 Neoverse V2 cores and 480\,GB of LPDDR5X memory, its H100 GPU has 96\,GB of HBM3, and its IOMMU is an Arm SMMUv3~\cite{gh200-characterization,arm-smmuv3-spec}.
The machine runs Ubuntu 24.04 with its NVIDIA-optimized Linux 7.0 kernel~\cite{linux-nvidia-kernel,nvidia-grace-ubuntu-guide}, NVIDIA driver 580.178.04, and 64\,KB pages, configured as NVIDIA's tuning guide for Grace recommends~\cite{nvidia-grace-tuning}.
The host side of \hw{} adds 460 lines of code to this kernel, in memory management and in the Arm IOMMU driver.

\noindent\textbf{Emulation.}
The host side of \hw{} runs as designed: it allocates record pages, reads their rows, and skips the same invalidations that it would skip with a hardware presence bit.
We emulate how the IOMMU sets and clears the presence bit.
The IOMMU driver makes the GPU fault when it uses a page whose presence bit is clear, and sets the bit in the record page before the GPU proceeds.
When an invalidation that covers the page completes, the driver clears the bit.
This emulation relies on the GPU and its driver to recover from these faults. Other devices either cannot recover from such faults or would need their drivers changed.
An IOMMU with \hw{} sets the bit on its page walk without such a fault, so the emulation underestimates the performance of \hw{}.

\noindent\textbf{Workloads.}
The microbenchmarks follow Table~\ref{tab:micro-intel} on 64\,KB pages, and the \emph{migrate} microbenchmark moves memory between the CPU memory and the HBM3.
Of the four alternative approaches, we run \emph{Group Invalidation} and \emph{A-Bit Gate}.
\emph{Lazy Unbind} never unbinds, since a process stays bound while it holds a GPU context, and it holds its context for the whole run. \emph{No ATS} does not apply, as disabling ATS disables SVA on this machine.
Table~\ref{tab:apps-gh200} lists applications.
They need the GPU, so they have no \emph{Linux~(Unbound)} run, and their figures are normalized to \emph{Linux}.
Each application runs on 1 to 32 Grace cores. \emph{MuST} runs 1, 2, 4, and 8 ranks of 1 thread, and 8 ranks of 2 and 4 threads.

\vspace{-3mm}
\subsection{Microbenchmarks}
\label{sec:hw-micro}

\begin{figure*}[t]
\centering
\includegraphics[width=\textwidth]{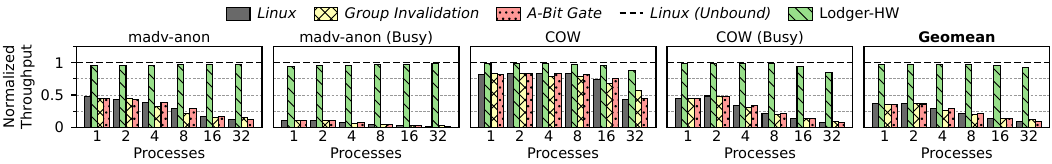}
\vspace{-7mm}
\caption{Throughput of \emph{madv-anon} and \emph{COW} with 1 to 32 bound processes on the GH200, normalized to \emph{Linux~(Unbound)}.}
\label{fig:scale-gh200}
\vspace{-4mm}
\end{figure*}

\begin{figure*}[t]
\centering
\includegraphics[width=0.9\textwidth]{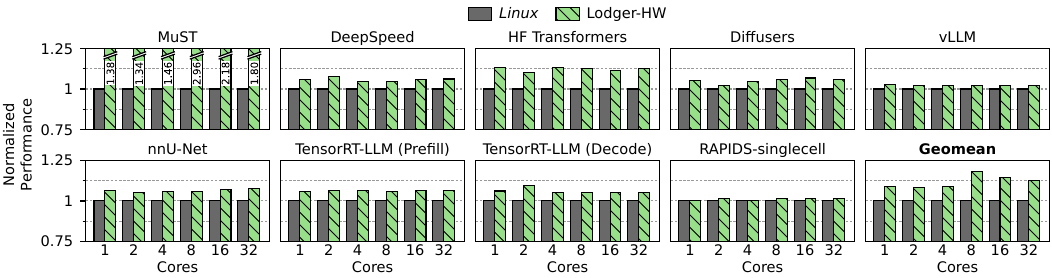}
\vspace{-4mm}
\caption{Performance of applications on 1 to 32 cores on the GH200, normalized to \emph{Linux}.}
\label{fig:apps-gh200}
\vspace{-2mm}
\end{figure*}

\noindent\textbf{Page Operations.}
Figure~\ref{fig:micro-gh200} shows the same 26 microbenchmarks on the GH200.
As with Intel, the binding alone halves their geometric mean under \emph{Linux}, to 52.2\% of \emph{Linux~(Unbound)}, while \emph{\hw{}} reaches 94.8\%.
The operations that suffer the most depend on the IOMMU and the device.
\emph{mremap} falls to 13.6\% under \emph{Linux}, because this SMMU has no range invalidation, and Linux sends one command for each 64\,KB page that \emph{mremap} moves.
A busy GPU acknowledges an invalidation later, so \emph{madv-anon} falls from 45.9\% with the device idle to 10.1\% with it busy.
\emph{\hw{}} reaches 94.6\% to 101.6\% in every microbenchmark except \emph{fork}.
In \emph{fork}, both bound configurations are slower than \emph{Linux~(Unbound)}, because the process carries a GPU context, which adds 85 regions and fork copies each of them. Still, \emph{\hw{}} outperforms \emph{Linux} by 16.2\% in this microbenchmark.

\noindent\textbf{Scalability.}
Figure~\ref{fig:scale-gh200} shows the same two microbenchmarks as Figure~\ref{fig:scale-intel}.
The shared invalidation queues limit \emph{Linux}: with 32 processes, it reaches 12.3\% of \emph{Linux~(Unbound)} in \emph{madv-anon} with the device idle, and only 1.8\% with it busy.
\emph{\hw{}} sends no invalidation, so its advantage grows as more processes share the queues: its geometric-mean speedup over \emph{Linux} in the two microbenchmarks, idle and busy, rises from 2.65$\times$ with 1 process to 10.16$\times$ with 32.

\noindent\textbf{Alternative Approaches.}
\emph{Group Invalidation} (Figure~\ref{fig:scale-gh200}) shares the waits but still sends every invalidation, so with 32 processes and the device idle, it reaches only 15.3\% in \emph{madv-anon}.
\emph{A-Bit Gate} matches \emph{Linux}, as on this processor the accessed bit of every entry that a COW replaces is already set: the accessed bit is no substitute for a device-only record.

\noindent\textbf{Device Faults.}
In \emph{swap-device} (Figure~\ref{fig:p2}), the GPU faults 9.9K to 12.8K times per second under \emph{Linux}, and never under \emph{\hw{}}, because its aging reads the presence bit and keeps these pages.

\vspace{-4mm}
\subsection{Applications}
\label{sec:hw-apps}
\vspace{-1mm}

\begin{figure*}[t]
\centering
\includegraphics[width=0.9\textwidth]{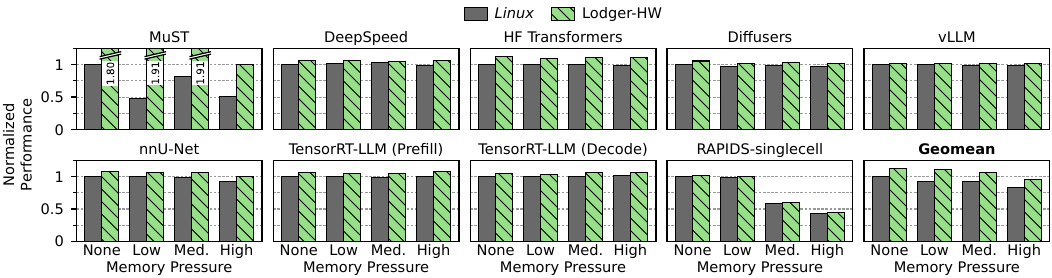}
\vspace{-3mm}
\caption{Performance at three levels of memory pressure on the GH200, normalized to \emph{Linux} without a limit.}
\label{fig:mem-gh200}
\vspace{-2mm}
\end{figure*}

Figure~\ref{fig:apps-gh200} shows the performance of the applications on 1 to 32 cores, normalized to \emph{Linux}.
\emph{\hw{}} outperforms \emph{Linux} at every core count, with a geometric-mean gain of 8.4\% to 18.2\%.
\emph{MuST} gains the most, 1.34$\times$ to 2.96$\times$.
Each page migrates to the GPU's HBM3 before the GPU first uses it, so the GPU holds no translation for the old mapping, and \emph{\hw{}} skips the invalidation that \emph{Linux} sends.
Moreover, the invalidations of \emph{MuST}'s ranks share the invalidation queues, so the gain is largest with 8 ranks.
Other applications average 5.3\% to 5.9\%.
\emph{RAPIDS-singlecell} gains the least, as invalidations take only 1.9\% of its run time under \emph{Linux}.

\vspace{-3mm}
\subsection{Memory Pressure}
\label{sec:hw-mem}
\vspace{-1mm}

Figure~\ref{fig:mem-gh200} shows the performance of the applications on 32 cores at the three levels of memory pressure.
\emph{\hw{}} outperforms \emph{Linux} on average by 21.2\%, 14.9\%, and 14.1\% under low, medium, and high pressure.
The gain is largest under low pressure mainly because \emph{MuST} gains 3.94$\times$, as reclaim adds its invalidations to those of the 8 ranks.
Under high pressure, the gain of \emph{MuST} drops to 1.96$\times$, because reclaim also swaps out pages that the GPU has used, and \emph{\hw{}} must invalidate them.
The other applications gain 1.4\% to 12.5\%.
Overall, across all core counts and limits, \emph{\hw{}} outperforms \emph{Linux} by 13.4\% on average.

\vspace{-3mm}
\subsection{Cost of \hw{}}
\label{sec:hw-overhead}
The host side of \hw{} adds two overheads: it allocates a record page with every page-table page, and it reads rows of presence bits when it changes the entries of a bound process.

\noindent\textbf{Record Pages.} Every process incurs the cost of record pages, whether or not it binds a device.
Record pages double the memory used by the page tables.
With 64\,KB pages, a full page-table page maps 512\,MB, so its record page adds 0.012\% to the mapped memory.
With 4\,KB pages, it adds 0.2\%.

The host allocates and zeroes a record page whenever it creates a page-table page.
To measure this cost, we run two operations in an unbound process on the \hw{} kernel and on unmodified Linux: \emph{fork}, which creates page-table pages, and \emph{madv-anon}, which does not.
Record pages add 8.1\,$\mu$s to the 52.3\,$\mu$s of one \emph{fork}, i.e., 15.5\%, and add no measurable time to \emph{madv-anon}.
In a bound process, \emph{\hw{}} still outperforms \emph{Linux} by 16.2\% in \emph{fork} (\S~\ref{sec:hw-micro}).

\noindent\textbf{Row Reads.} When the host changes the entries of a bound process, it reads one row per IOMMU for each page-table page.
We run \emph{madv-anon} in a bound process.
The device remains idle, so the host reads the rows and sends no invalidation.
The reads add 17\,ns to the 3.1\,$\mu$s of one \emph{madv-anon} operation, i.e., 0.5\%.
A row may be absent from the CPU cache.
To measure this case, we evict the rows from the cache before each operation and subtract the time of the eviction alone.
In \emph{madv-anon}, such a read takes 210\,ns, so when every row misses, the reads add 0.22\,$\mu$s to each operation, i.e., 7.3\%. In comparison, binding under \emph{Linux} more than doubles the time of this operation (\S~\ref{sec:hw-micro}).

\noindent\textbf{Presence-Bit Clears.} \hw{} uses the same aging rules as \sw{} and sends the same invalidations.
The IOMMU clears the presence bits when these invalidations complete, so the host avoids the clearing cost of \sw{}.

\section{Related Work}
\label{sec:related}

\noindent\textbf{IOMMU Overhead.}
Without SVA, a driver maps the memory accessed by its device into an I/O page table.
Prior work measures the IOMMU overhead~\cite{ben-yehuda-ols07,amit-wiosca10,agarwal-hotnets22} and reduces it by speeding up the allocation of I/O virtual addresses~\cite{malka-fast15,peleg-atc15}, replacing the I/O page table with a flat, circular table~\cite{riommu-asplos15}, permanently mapping buffers~\cite{markuze-asplos16,damn-asplos18}, partitioning translation caches and prefetching translations~\cite{hypertrio-isca20}, and lowering the cost of each IOTLB miss~\cite{fastsafe-sosp24}.
With SVA, a device uses a process's page table directly and requires no I/O page-table mappings; \system{} reduces the cost of device maintenance.

\vspace{2pt}
\noindent\textbf{Shared Address Spaces.}
Unlike SVA, on-demand paging for network controllers~\cite{odp-asplos17} and Linux HMM~\cite{linux-hmm} give the device its own page table, which a driver populates on device page faults.
Prior work examines the performance of DSA~\cite{kuper-asplos24,lightdsa-eurosys26}, of the memory that the CPU and GPU share on the GH200~\cite{gh200-characterization}, of page fault handling in GPU unified memory~\cite{allen-uvm-sc21,cooper-svm-ics24}, and of address translation, page faults, and TLB shootdowns on a GPU~\cite{vesely-ispass16}.
We measure the overhead that SVA binding adds to a process's memory management.

\vspace{2pt}
\noindent\textbf{TLB Shootdowns.}
After a mapping change, the host must invalidate the TLBs that cache the old translation.
Prior work notifies only the TLBs that may do so.
For CPUs, it identifies these TLBs using per-core page tables~\cite{radixvm-eurosys13}, the accessed bit~\cite{abis-atc17}, or a shared TLB directory in hardware~\cite{didi-pact11}.
For devices, virtual pinning migrates a pinned DMA page without an invalidation if the accessed bit of its I/O page-table entry is clear~\cite{virtpin-asplos27}.
At page faults, IDYLL's driver tracks which GPUs map each page, so a migration notifies only those GPUs~\cite{idyll-micro23}.
Border Control~\cite{border-control-micro15} and ShareMMU~\cite{sharemmu-micro26} track which untrusted accelerators have fetched the translation of each page, and ShareMMU's IOMMU forwards an invalidation only to these accelerators.
Other work delays or speeds up shootdowns for CPUs~\cite{latr-asplos18,dontshoot-eurosys20}, or delays them for GPU device memory~\cite{moonbright-osdi26}.
None of these techniques allows the host to skip invalidations under SVA, whereas with \system{} the host sends no invalidation for a page that the device has not used.

\vspace{2pt}
\noindent\textbf{Page Access Tracking.}
Systems for memory reclaim and tiering track CPU accesses to distinguish hot pages from cold pages, using page-table accessed bits~\cite{google-far-memory-asplos19,damon-middleware19,telescope-atc24}, page faults~\cite{thermostat-asplos17,tpp-asplos23}, or sampled processor events~\cite{hemem-sosp21}.
coIOMMU, VPRI, and VIO avoid pinning all the memory of a virtual machine by learning which pages its passthrough devices use for I/O~\cite{coiommu-atc20,vpri-sosp24,vio-osdi25}.
ObservUVM uses the access counters built into GPUs to guide eviction and prefetching in GPU unified memory~\cite{observuvm-isca26}.
\system{} gives the host a record of the pages that the device uses, and bases aging for SVA on this record.

\vspace{-2mm}
\section{Conclusion}
\label{sec:conclusion}
\vspace{-1mm}

With SVA, the host cannot see which pages a device uses, so Linux treats binding as use, and every page of a bound process incurs the cost of device maintenance on every mapping change and during reclaim.
\system{} gives the host a record of the pages that a device uses, and memory management follows this record.
\sw{} builds the record from the EA bit of the Intel IOMMU by changing only the Linux kernel, and \hw{} adds a presence bit that every IOMMU can maintain.
On an Intel server, \sw{} improves the performance over Linux by 14.5\% on average.
On an NVIDIA GH200, an emulated \hw{} improves the performance over Linux by 13.4\% on average.

\bibliographystyle{plainurl}
\bibliography{references}

\end{document}